\documentclass{llncs}
\usepackage[T1]{fontenc}
\usepackage[utf8]{inputenc}
\usepackage{amsmath,amssymb}
\usepackage{mathtools}
\usepackage[colorlinks=true,linkcolor=blue,citecolor=blue,urlcolor=blue]{hyperref}
\usepackage{xcolor}
\usepackage{booktabs}
\usepackage{enumitem}
\usepackage{cleveref}
\usepackage{dsfont}
\newcommand{\doi}[1]{\texttt{doi:~#1}}
\newcommand{\ket}[1]{|#1\rangle}
\newcommand{\bra}[1]{\langle #1|}

\newcommand{\Perm}{\mathsf{Perm}}
\newcommand{\Func}{\mathsf{Func}}
\newcommand{\Adv}{\mathbf{Adv}}
\newcommand{\Bad}{\mathsf{Bad}}
\newcommand{\calA}{\mathcal{A}}

\newcommand{\calX}{\mathcal{X}}

\newcommand{\set}[1]{\{0,1\}^{#1}}
\newcommand{\concat}{\mathbin{\|}}
\newcommand{\xor}{\oplus}
\newcommand{\sample}{\leftarrow}
\newcommand{\trunc}{\mathsf{trunc}}

\begin{document}

\title{Quantum Pseudorandomness of Concatenation-Keyed Permutation-based Functions}

\titlerunning{Quantum Pseudorandomness of Concatenation-Keyed Permutation-based Functions}

\author{Min Liang\inst{1,}\inst{2}, Fengmei Liu\inst{1,}\inst{2}}

\authorrunning{Min Liang, Fengmei Liu}

\institute{Data Communication Science and Technology Research Institute, Beijing 100191, China\\
\email{liangmin07@mails.ucas.ac.cn} \and
Beijing Key Laboratory of Post-Quantum Cryptography, Beijing 100191, China}

\maketitle

\begin{abstract}
Permutation-based design has become the dominant paradigm for modern symmetric
primitives, including the NIST standard SHA-3, Ascon, and ChaCha20. We study the quantum pseudorandomness of
permutation-based functions in the quantum ideal
permutation model with fully quantum access to all oracles.

In quantum ideal permutation model, we prove the quantum
pseudorandomness of three permutation-based functions---namely $E^{I}_k(x)=P(k\concat x)\xor(k\concat 0^m)$,
$E^{II}_k(x)=P(k\concat x)\xor(k\concat x)$, and $E^{III}_k(x)=\trunc_r(P(k\concat x))$. These three constructions are, in order, a variant of Even-Mansour cipher, the underlying structure of Salsa/ChaCha20, and the single-round keyed sponge. All these constructions use \emph{concatenation} rather than \emph{XOR} while absorbing the key. In order to achieve the quantum security proof, we propose a decoupling lemma which is useful for proving quantum security of concatenation-keyed constructions. Finally, we settle two minimality questions: $E^{I}_k$ is a minimal QPRP with only one permutation call, and the truncated construction $E^{III}_k(x)$ is the minimal QPRF obtainable from a single permutation call.
\end{abstract}

\section{Introduction}

\subsection{Permutation-based Symmetric Cryptography}

Pseudorandom functions are traditionally built upon block ciphers. With the
ongoing trend towards permutation-based cryptography, however, it is natural to
investigate the design and analysis of \emph{public-permutation-based}
pseudorandom functions and permutations (PRFs/PRPs).

Permutation-based design
treats public permutation as a \emph{public} primitive and builds keyed
schemes---encryption, authentication, and pseudorandom functions---on top of
it, without any key schedule. This paradigm has become ubiquitous in modern
symmetric cryptography. The SHA-3 winner Keccak~\cite{BDPV11}, the NIST
lightweight cryptography standard Ascon~\cite{DEMS21}, and the authenticated
encryption scheme Xoodyak are all based on sponge-like modes around a public
permutation, and the ChaCha20 stream cipher~\cite{Bernstein08,ChaChaRFC} is a
permutation-based construction with a feed-forward. The central appeal of the
approach is simplicity and efficiency: the permutation is the only
cryptographic component, so implementations are compact and easy to analyze in the ideal permutation model.

In the ideal permutation model, the security of such schemes is typically reduced to the indistinguishability of a keyed construction built on a public
random permutation $P$ from a truly random function (or permutation). The
classical security of permutation-based PRFs is by now well understood:
constructions making a single permutation call enjoy at most the birthday
bound $\Theta(2^{n/2})$ bits of security~\cite{CLM19}, while two-call
constructions such as the Sum of Even--Mansour (SoEM) achieve beyond-birthday
security $\Theta(2^{2n/3})$~\cite{CLM19}. In this paper we investigate
permutation-based pseudorandom functions and permutations, but we do not aim to
push security beyond the birthday bound; rather, we target security against
\emph{quantum} adversaries.

\subsection{Existing Permutation-based PRF Designs}\label{sec:designs}

We briefly recall the main families of permutation-based PRFs that are related to this paper.

\paragraph{Even--Mansour (EM).}
The (two-key) Even--Mansour cipher~\cite{EM97} is
$E_{k_1,k_2}(x)=P(x\xor k_1)\xor k_2$. It achieves birthday-bound PRP
security $O(q_P q_E/2^n)$ in the ideal permutation model~\cite{EM97,DKS12}, where $q_P,q_E$ are the number of queries to $P$ and $E_{k_1,k_2}$.
It is the minimal construction turning a public permutation into a
pseudorandom permutation by way of two XOR-key masks.

\paragraph{Beyond-birthday constructions.}
Chen, Lambooij and Mennink~\cite{CLM19} initiated the systematic study of
building PRFs from public permutations. They proposed two-call constructions
with beyond-birthday security. The first one is the \emph{Sum of Even--Mansour}
\[
\mathsf{SoEM}_{K_1,K_2}(m)=P_1(m\xor K_1)\xor K_1 \xor P_2(m\xor K_2)\xor K_2,
\]
which achieves $\Theta(2^{2n/3})$ security when the two permutations and two
keys are independent (the variant $\mathsf{SoEM22}$). The second one is the \emph{Sum of
Key-Alternating Ciphers}
\[
\mathsf{SoKAC}_K(m)=P_2\bigl(P_1(m\xor K)\xor K\bigr)\xor K \xor P_1(m\xor K)\xor K,
\]
proposed with a claimed $2^{2n/3}$ security that was subsequently revisited.
At least two permutation calls are necessary to go beyond the birthday bound
in the classical setting~\cite{CLM19}.

\paragraph{Variable-input-length PRFs.}
The \emph{keyed sponge}~\cite{BDPV08,ADMV15,BDPVA12} absorbs a key, then the
message, and squeezes output, achieving security limited by its capacity.
Depending on where the key is inserted, one speaks of the \emph{prefix keyed
sponge} (key absorbed first). \emph{Kirby}~\cite{LBD23} is a recent
feed-forward VIL-PRF that supports full-state absorption \emph{and} full-state
squeezing (unlike the sponge), and is a generalization of the Salsa/ChaCha
family. \emph{Farfalle}~\cite{BDP16} is a doubly-extendable keyed (deck)
function oriented towards parallel expansion, with the provable instantiation
Farasha~\cite{ABJ22}.

\subsection{Classical and Quantum Security}

In the classical ideal permutation model, the picture is settled: one-call
PRFs are birthday-bounded, two-call constructions can reach $2^{2n/3}$ bits, and
the Even--Mansour cipher is birthday-bound and tight~\cite{EM97,DKS12,CLM19}.

In the quantum setting, Kuwakado and
Morii~\cite{KM10} showed that the Even--Mansour construction
$E_{k_1,k_2}(x)=P(x\xor k_1)\xor k_2$ is completely broken by Simon's
algorithm~\cite{Sim97} using $O(n)$ quantum superposition queries, because the
function $f(x)=E_{k_1,k_2}(x)\xor P(x)$ has hidden period $k_1$. So it is
insecure in the Q2 model. For two-call constructions, Shinagawa and
Iwata~\cite{SI22} gave quantum attacks breaking SoEM1, SoEM21, and SoEM22 in
$O(2^{n/2})$ queries, and Sun et
al.~\cite{SGX25} gave further key-recovery attacks with improved
quantum-time/classical-data tradeoffs. Very recently, Alagic, Carolan, Majenz
and Tokat~\cite{ACMT26} proved that the \emph{two-round} Even--Mansour
construction is a strong QPRP in the Q2 model, and---crucially for us---that
\emph{essentially any} construction that makes a single call to a public
permutation is quantumly insecure. The
quantum security of the XOR of permutations was analyzed via Fourier
analysis~\cite{CHJ26}. The quantum security of sponge-based constructions was
studied in~\cite{CHS19}.

This impossibility result applies only to constructions whose domain and range
coincide. It therefore does not rule out two natural questions, which we settle
in this paper: does there exist a \emph{quantum-secure PRF} making a single
permutation call? And, if the domain may be injectively mapped into a strictly
larger range, does there exist a \emph{quantum-secure PRP} making a single
permutation call? We answer both in the affirmative---with Constructions~3
and~1, respectively---in Sections~\ref{sec:minimality-prf}
and~\ref{sec:minimality}.

\subsection{Our Contributions}\label{sec:constructions}

Within the single-call regime, Chen et al.~\cite{CLM19} showed that any PRF
built from a single permutation call with linear pre- and post-processing
achieves at most the birthday bound. We study the following three
single-call constructions that absorb the key by \emph{concatenation} rather
than XOR.

\begin{definition}[Construction 1]\label{def:V1}
Let $P:\set{n+m}\to\set{n+m}$ be a public random permutation, $k\sample\set{n}$
be the secret key, and $x\in\set{m}$ be the message. Define
\[
E^{I}_k(x)=P(k\concat x)\xor(k\concat 0^m).
\]
In Boneh and Shoup's Book \cite{Bon20}(see Exercise 4.22), this construction is seen as a variant of the Even-Mansour cipher.
\end{definition}

The map $x\mapsto E^I_k(x)$ is injective; its inverse on the image is
$E^{I,-1}_k(y)=P^{-1}\bigl(y\xor(k\concat 0^m)\bigr)_{[n+1..n+m]}$, but in the
security model the adversary is given only \emph{forward} access to
$E^I_k$ (see Section~\ref{sec:constr1}).

\begin{definition}[Construction 2]\label{def:V2}
With the same notation, define
\[
E^{II}_k(x)=P(k\concat x)\xor(k\concat x).
\]
\end{definition}

Construction~2 is the feed-forward structure underlying the Salsa and ChaCha
stream ciphers: in ChaCha20 the key and nonce occupy fixed positions of the
initial state, a public permutation is applied, and the output is the XOR of
the permuted state with the initial state, exactly mirroring
$E^{II}_k(x)=P(k\concat x)\xor(k\concat x)$~\cite{Bernstein08,ChaChaRFC}.
ChaCha20 is deployed in the TLS protocol that protects HTTPS connections: it
encrypts messages by building a PRF and running it in counter mode, and this
ChaCha20 PRF essentially adopts Construction~2.

\begin{definition}[Construction 3]\label{def:V3}
With the same notation, and for an output length $1\leq r<n+m$, define
\[
E^{III}_k(x)=\trunc_r\bigl(P(k\concat x)\bigr),
\]
where $\trunc_r(\cdot)$ keeps the first $r$ bits of its input.
\end{definition}

Construction~3, discussed in
Section~\ref{sec:minimality-prf}, is a special case of the prefix keyed sponge
and is instantiated by KMAC.

\paragraph{Why concatenation instead of XOR.}
Concatenating the key to the message before applying $P$ removes the periodic
structure, which is exploited by Simon's algorithm against
XOR-based keying~\cite{KM10}. In the Q2 model, XOR-based keying creates the
algebraic relation $f(x)=f(x\xor k)$ directly; concatenation separates the key
space from the message space inside the permutation input, ruling this out.

We carried out a systematic quantum security analysis of permutation-based
PRFs in the Q2 model. Our main contributions are as follows.

\begin{enumerate}[leftmargin=*]
\item We establish a \emph{decoupling lemma} (Lemma~\ref{lem:decouple}) that
separates the key-dependent slice $S_k=\{k\concat x:x\in\set{m}\}$ from the
direct $P/P^{-1}$ interface of the compressed permutation oracle. This lemma is
the main technical ingredient underlying the quantum security proofs of our
concatenation-keyed constructions: once the slice is decoupled, the proofs for
$E^I_k$, $E^{II}_k$ and $E^{III}_k$ (Sections~\ref{sec:constr1},
\ref{sec:constr2} and~\ref{sec:minimality-prf}) all reduce to the elementary
comparison of a random injection with a random function.
\item We prove that Construction~1 is a QPRP and Construction~2 is a QPRF, both in the Q2 model with advantage
$O(q_P^2/2^n+q_E^3/2^{n+m})$, and that these bounds are tight by matching
quantum attacks of advantage $\Omega(q_P^2/2^n)$
(Sections~\ref{sec:constr1} and~\ref{sec:constr2}).
\item We settle two minimality questions in Sections~\ref{sec:minimality} and~\ref{sec:minimality-prf}:
Construction~1 is a minimal QPRP in the single-call regime (in light of
\cite{ACMT26}), and Construction~3 ($\trunc_r(P(k\concat x))$ with $r\le m$) is
a minimal QPRF, with a proof of the advantage bound
$O(q_P^2/2^n+q_P^2/2^{n+m-r}+q_E^3/2^{n+m})$, whose $2^{n+m-r}$ term shows the
security degrades as the output length $r$ approaches $n+m$.
\end{enumerate}

\section{Preliminaries}

\subsection{Notation}

For a positive integer $N$ we denote by $\set{N}$ the set of all $N$-bit
strings. For $u\in\set{n+m}$ we write $u_{[1..n]}$ for its first $n$ bits and
$u_{[n+1..n+m]}$ for its last $m$ bits, and $\trunc_r(u)$ for its first $r$
bits. We write $a\concat b$ for concatenation, $a\xor b$ for bitwise XOR, and
$0^m$ for the $m$-bit all-zero string. For a finite set $\calX$,
$x\sample\calX$ denotes uniform sampling. We let $\Perm(N)$ denote the set of
all permutations on $\set{N}$ and $\Func(N)$ the set of all functions
$\set{N}\to\set{N}$.

\subsection{Quantum Security Model}\label{sec:models}

We consider the ideal permutation model. A public permutation
$P\sample\Perm(n+m)$ is accessible to all parties (including the adversary)
via a bidirectional oracle: the adversary may query $P(u)$ and $P^{-1}(v)$. A
keyed construction $E_k$ built from $P$ is additionally given as an oracle.
Following~\cite{Zha12,BZ13}, we work in the \emph{quantum ideal permutation
model} with full superposition access to all oracles (the Q2 model): the
adversary may query every oracle---$P$, $P^{-1}$, and $E_k$ (and $E_k^{-1}$
where applicable)---in quantum superposition, i.e., through the unitaries
$|u\rangle|y\rangle\mapsto|u\rangle|y\xor P(u)\rangle$,
$|v\rangle|z\rangle\mapsto|v\rangle|z\xor P^{-1}(v)\rangle$, and
$|x\rangle|w\rangle\mapsto|x\rangle|w\xor E_k(x)\rangle$.

All of our security results are stated and proved in this model. We let $q_P$
denote the number of quantum queries to $P/P^{-1}$ and $q_E$ the number of
queries to the construction oracle. The PRF distinguishing advantage of a
quantum adversary $\calA$ against $E_k$ is
\[
\Adv^{\mathrm{QPRF}}_{E_k}(\calA)=
\Bigl|\Pr[\calA^{P,P^{-1},E_k}=1]-
\Pr[\calA^{P,P^{-1},R}=1]\Bigr|,
\]
the probabilities being over $P$, $k$, and $R$, and the internal
randomness of $\calA$. For simplicity, we write it as $\Adv^{\mathrm{QPRF}}_{\calA}$. If $R$ is replaced with random injection $\Pi$, the distinguishing advantage of an
adversary $\calA$ is $\Adv^{\mathrm{QPRP}}_{\calA}$.

For two probability distributions $\mu,\nu$ on a finite set $\Omega$, their
\emph{total variation distance} (statistical distance) is
\[
\mathrm{TV}(\mu,\nu)\;=\;\frac12\sum_{x\in\Omega}\bigl|\mu(x)-\nu(x)\bigr|
\;=\;\frac12\,\|\mu-\nu\|_1.
\]
For two density operators $\rho,\sigma$ on the same space we use the trace
distance, the quantum analogue
\[
\mathrm{TV}(\rho,\sigma)\;=\;\frac12\,\|\rho-\sigma\|_1
\;=\;\frac12\,\mathrm{tr}\,|\rho-\sigma| .
\]
Total variation distance cannot increase under post-processing: for any function $f$ of the transcript $T$,
\[
\mathrm{TV}(f(D_0),f(D_1)) \leq \mathrm{TV}(D_0,D_1),
\]
where $f(D)$ denotes the distribution of $f(T)$ for $T\sim D$. Apply this to the adversary's final decision. Let $T$ be the transcript of all answers the adversary $\calA$ receives, with distribution $D_0$ in the real world and $D_1$ in the ideal world. Let the adversary $\calA$ finally output the classical bit $f(T)\in\{0,1\}$. Then
\[
\mathrm{TV}(f(D_0),f(D_1))=|\mathrm{Pr}_{T\sim D_0}[f(T)=1]-\mathrm{Pr}_{T\sim D_1}[f(T)=1]|=\Adv(\calA).
\]
Hence $\Adv(\calA)\leq \mathrm{TV}(D_0,D_1)$, and every bound on $\mathrm{TV}$ proved below holds also for $\Adv(\calA)$ as well. For the quantum case, quantum states $\rho,\sigma$ can be seen as two distributions, so the similar result holds for quantum adversary.

\subsection{Quantum Analysis Tools}\label{sec:attacks}

\paragraph{Simon's algorithm.}
Simon's algorithm~\cite{Sim97} solves the hidden-period problem: given quantum
oracle access to $f:\set{n}\to\set{n}$ satisfying
$f(x)=f(y)\iff x=y\xor s$ for some hidden $s\neq 0$, it recovers $s$ with $O(n)$
quantum queries and $O(n^3)$ classical post-processing.

\paragraph{Simon's attack on Even--Mansour.}
Kuwakado and Morii~\cite{KM10} applied Simon's algorithm to
$E_{k_1,k_2}(x)=P(x\xor k_1)\xor k_2$: the function
$f(x)=E_{k_1,k_2}(x)\xor P(x)=P(x\xor k_1)\xor k_2\xor P(x)$ satisfies
$f(x\xor k_1)=f(x)$, so it has hidden period $k_1$. This breaks EM with
$O(n)$ quantum superposition queries. The same idea breaks any construction
that can be rewritten as $g(x\xor s)$ for a secret shift $s$.

\paragraph{Grover's search.}
Grover's algorithm~\cite{Gro96} finds a marked element in an unstructured
$2^n$-element set with $\Theta(2^{n/2})$ quantum queries. We use it to obtain
the matching lower-bound attacks of advantage $\Omega(q_P^2/2^n)$ in
Sections~\ref{sec:constr1} and~\ref{sec:constr2}.

\section{Decoupling Lemma}\label{sec:tools}

\paragraph{Compressed permutation oracle.}
Zhandry's compressed oracle~\cite{Zha19} represents a random function by a
quantum database initialized in a uniform superposition over all function
tables and updated unitarily on each query. Its \emph{permutation} variant,
the \emph{compressed permutation oracle}~\cite{Carolan26}, represents a random permutation
$P\sample\Perm(N)$ by a database. That database is a superposition over some bijections,
with the query unitary implemented so that bijectivity is preserved. In each query, a
fresh output is sampled uniformly among the still-unused values (lazy
sampling). The technique supports a ``record query'' operation
that decomposes the database into standard components, which yields the
following lemma we rely on. The semi-classical oracle of Ambainis, Hamburg
and Unruh~\cite{AHU19} is a related alternative in compressed oracle framework.

\begin{lemma}\label{lem:owth-perm}
Let $P\sample\Perm(N)$ be represented by a compressed permutation oracle, and
let $S\subseteq\set{N}$ be a marked set of size $M$. Consider an adversary
making $q_P$ quantum queries to $P$ and $P^{-1}$, whose initial state is independent of
$P$ and $S$. The probability that the adversary ever queries
(forward or inverse) a point of $S$ is at most $O(q_P^2 M/N)$.
\end{lemma}

\begin{proof}
Represent $P$ by the compressed permutation oracle, and let $\Bad$ be the event
that the database records an input of $S$, with $\Pi_{\Bad}$ the corresponding
projector. A query only adds records and never deletes one, so $\Pi_{\Bad}$ is
monotone. Write the state after $t$ queries in its record decomposition
$\ket{\psi_t}=\ket{\psi^{G}_t}+\ket{\psi^{B}_t}$, where
$\ket{\psi^{B}_t}=\Pi_{\Bad}\ket{\psi_t}$ is the bad component (some input of
$S$ already recorded) and $\ket{\psi^{G}_t}=\ket{\psi_t}-\ket{\psi^{B}_t}$ is
the good component. Let $U_t$ be the $t$-th query (forward or inverse), and
decompose the pre-query state as
$\ket{\psi_{t-1}}=\ket{\psi^{G}_{t-1}}+\ket{\psi^{B}_{t-1}}$. Since
$\ket{\psi_t}=U_t\ket{\psi_{t-1}}$,
\begin{equation}
\begin{aligned}
\|\Pi_{\Bad}\ket{\psi_t}\|
&\ =\ \|\Pi_{\Bad}U_t\ket{\psi_{t-1}}\|\\
&\ =\ \|\Pi_{\Bad}U_t(\ket{\psi^{G}_{t-1}}+\ket{\psi^{B}_{t-1}})\|\\
&\ \le\ \|\Pi_{\Bad}U_t\ket{\psi^{G}_{t-1}}\|
\ +\ \|\Pi_{\Bad}U_t\ket{\psi^{B}_{t-1}}\|\\
&\ =\ \|\Pi_{\Bad}U_t\ket{\psi^{G}_{t-1}}\|
\ +\ \|\Pi_{\Bad}\ket{\psi_{t-1}}\| .
\end{aligned}
\label{eq:owth-rec}
\end{equation}
Here the second line substitutes the decomposition of $\ket{\psi_{t-1}}$, and
the third line is the triangle inequality. For the last line, a query only adds
records and never deletes one, so $U_t$ maps the bad subspace into itself
($\Pi_{\Bad}U_t\Pi_{\Bad}=U_t\Pi_{\Bad}$); as
$\ket{\psi^{B}_{t-1}}=\Pi_{\Bad}\ket{\psi_{t-1}}$ and $U_t$ is unitary, this
yields $\|\Pi_{\Bad}U_t\ket{\psi^{B}_{t-1}}\|
=\|\Pi_{\Bad}U_t\Pi_{\Bad}\ket{\psi_{t-1}}\|
=\|U_t\Pi_{\Bad}\ket{\psi_{t-1}}\|
=\|\Pi_{\Bad}\ket{\psi_{t-1}}\|$.
For the first term, in the good component $\ket{\psi^{G}_{t-1}}$, no input of $S$ has been recorded, so
every input of $S$ is still unassigned and a query touching such an input records
it. Writing the query register of $\ket{\psi^{G}_{t-1}}$ as
$\sum_{x}\alpha^{(t)}_x\ket{x}\otimes\ket{\mathrm{aux}_x}$, the newly bad
squared amplitude is exactly the mass of that register on $S$,
\begin{equation}
\|\Pi_{\Bad}U_t\ket{\psi^{G}_{t-1}}\|^2
\ =\ \sum_{x\in S}\bigl|\alpha^{(t)}_x\bigr|^2\ =:\ p_t .
\label{eq:owth-pt}
\end{equation}
An inverse query is handled identically: in the good branch it samples its
preimage uniformly among the still-unassigned inputs, of which $S$ is a fraction
$M/(N-t)\le 2M/N$ whenever $t\le N/2$, so the same bound holds up to a constant
factor. Now use the independence hypothesis. In the good branch the database has
recorded no input of $S$ and hence carries no information about the marking, and
the adversary's own state is independent of the marking by assumption; therefore
the amplitudes $\alpha^{(t)}_x$ do not depend on the choice of $S$. Averaging
$p_t$ over the uniform choice of a marked set $S$ of size $M$,
\begin{equation}
\frac{1}{\binom{N}{M}}\sum_{S:\ |S|=M} p_t
\ =\ \frac{1}{\binom{N}{M}}\sum_{S}\sum_{x\in S}\bigl|\alpha^{(t)}_x\bigr|^2
\ =\ \frac{M}{N}\sum_{x}\bigl|\alpha^{(t)}_x\bigr|^2
\ =\ \frac{M}{N},
\label{eq:owth-avg}
\end{equation}
because each point $x$ lies in exactly $\frac{M}{N}\binom{N}{M}$ of the
$M$-subsets and $\sum_x\bigl|\alpha^{(t)}_x\bigr|^2=1$. For a fixed $S$, unrolling
the induction gives
$\|\Pi_{\Bad}\ket{\psi_{q_P}}\|\le\sum_{t=1}^{q_P}\sqrt{p_t}$. Hence, applying the
Cauchy--Schwarz inequality after averaging over $S$,
\begin{equation}
\begin{aligned}
\Pr[\Bad]
&=\frac{1}{\binom{N}{M}}\sum_{S}\|\Pi_{\Bad}\ket{\psi_{q_P}}\|^2
\le\frac{1}{\binom{N}{M}}\sum_{S}\Bigl(\sum_{t=1}^{q_P}\sqrt{p_t}\Bigr)^2 \\
&\le\frac{q_P}{\binom{N}{M}}\sum_{S}\sum_{t=1}^{q_P}p_t
\ =\ q_P\sum_{t=1}^{q_P}\frac{M}{N}
\ =\ \frac{q_P^2 M}{N},
\end{aligned}
\label{eq:owth-bound}
\end{equation}
which is the claimed bound.\qed
\end{proof}

Lemma~\ref{lem:decouple} is the key technique of all our security proofs. The
difficulty it resolves is that, in the Q2 model, the adversary interacts with
the \emph{same} permutation through two interfaces at once: directly with the
whole of $P/P^{-1}$, and through $E_k$ with the key-dependent slice
$S_k=\{k\concat x:x\in\set{m}\}$. Because both interfaces read one permutation,
the values seen through $E_k$ are entangled with the rest of $P$ and cannot be
treated as fresh randomness. The lemma \emph{decouples} the slice from the
direct interface: item~(a) hides the key, item~(b) bounds the probability that
a direct query touches $S_k$, and item~(c) shows that, conditioned on
$\lnot\Bad$, the slice is never touched by direct $P/P^{-1}$ queries and therefore behaves
as a lazily sampled random injection, independent of the rest of $P$. After
this decoupling, each construction reduces to the elementary comparison of a
random injection with a random function, which explains the lemma's name.

\begin{lemma}[Decoupling lemma]\label{lem:decouple}
Let $P\sample\Perm(n+m)$ be represented by a compressed permutation oracle with
a separate register holding $k\sample\set{n}$, let
$S_k=\{k\concat x:x\in\set{m}\}$, and let $E_k$ be any of the constructions
$E^{I}_k$, $E^{II}_k$, $E^{III}_k$ (Definitions~\ref{def:V1}--\ref{def:V3}),
queried as an oracle. Then:
\begin{enumerate}[label=(\alph*)]
\item Symmetry. Let $View_k$ denote the adversary's view when the key is $k$. Then $\forall k,k'\in\{0,1\}^n$, $View_k$ is identically distributed with $View_{k'}$, so the view is independent of $k$; in particular $E_k$-queries reveal no information about $k$.
\item Bad event. Let $\Bad$ be the event that a direct $P$ or $P^{-1}$ query
touches $S_k$. Then $\Pr[\Bad]\le O(q_P^2/2^n)$.
\item Output distribution. Let $D_{E_k|\lnot\Bad}$ denote the distribution of the $E_k$-outputs on the $q_E$ distinct queried inputs, conditioned on $\lnot\Bad$. Let $D_R$ denote the distribution of $q_E$ independent uniform outputs of random function $R$ with the same domain and codomain with $E_k$. Against $q_E$ superposition queries,
    \[
    \mathrm{TV}(D_{E_k|\lnot\Bad},D_R)\ \leq\ \mathrm{TV}(D_{E_k},D_R)\ +\ O(q_P^2/2^{n+m}),
    \]
    where $D_{E_k}$ is the distribution of the $E_k$-outputs on the $q_E$ distinct queried inputs.
\end{enumerate}
\end{lemma}

\begin{proof}
Write $N=2^{n+m}$, and in items (a)--(b) let $M=2^m=|S_k|$, so that each slice
$S_k$ occupies a fraction $M/N=2^{-n}$ of the domain.

\textbf{(a)} Fix an arbitrary permutation $\pi$ of the key space
$\set{n}$, and define the domain permutation
$\rho_\pi:\set{n+m}\to\set{n+m}$ by $\rho_\pi(k\concat x)=\pi(k)\concat x$: it
permutes the key part of a domain point and leaves the message part fixed. We
construct a symmetry of the whole experiment that turns the key $k$ into
$\pi(k)$.

First, $P\mapsto P\circ\rho_\pi^{-1}$ is a
bijection of $\Perm(n+m)$ (its inverse is $P\mapsto P\circ\rho_\pi$), so it
permutes the basis states of the permutation database and leaves the uniform
superposition $\sum_{P\in\Perm(n+m)}\ket{P}$ unchanged, and likewise
$k\mapsto\pi(k)$ leaves the uniform key unchanged.

Second, every oracle interface is equivariant under relabeling. Write $P'=P\circ\rho_\pi^{-1}$. A
direct forward query $y$, relabeled to input $\rho_\pi(y)$, receives
$P'(\rho_\pi(y))=P(y)$---exactly the original answer; a direct inverse query
$z$ receives $(P')^{-1}(z)=\rho_\pi(P^{-1}(z))$, the original answer relabeled
by $\rho_\pi$; and, since $\rho_\pi^{-1}(\pi(k)\concat x)=k\concat x$, the
construction answers satisfy
\begin{equation}
E^{c}_{\pi(k)}(x)\ \text{under}\ P'
\ =\ \lambda\bigl(E^{c}_{k}(x)\ \text{under}\ P\bigr),
\qquad c\in\{I,II,III\},
\label{eq:sym-constr}
\end{equation}
where $\lambda$ is the output bijection
\begin{equation}
\begin{aligned}
\lambda(y)&=y\xor(k\concat 0^m)\xor(\pi(k)\concat 0^m) &&(E^{I}),\\
\lambda(y)&=y\xor(k\concat x)\xor(\pi(k)\concat x) &&(E^{II}),\\
\lambda(y)&=y &&(E^{III}),
\end{aligned}
\label{eq:sym-lambda}
\end{equation}
i.e., $\lambda$ replaces the key part of the output mask by $\pi(k)$ (and is the
identity for $E^{III}$, which has no mask). In formula \eqref{eq:sym-constr}, there are four relabeling operations:
(1) $k\mapsto\pi(k)$, (2) $P\mapsto P'$, (3) $\rho_\pi$ on direct-query
inputs/outputs, (4) $\lambda$ on $E$-outputs. Hence the simultaneous relabeling maps the experiment with key $k$
to the experiment with key $\pi(k)$. Then it produces, register by register, the
same transcript up to fixed bijections. Each of (1)--(4) is a bijection (hence
a unitary) on its register and (2) is measure-preserving, so the two
experiments have identical distributions.

Since $\pi$ ranges over all
permutations of $\set{n}$, every key is reachable from every other, and the
adversary's view is the same for every key $k$. In particular the key register
stays in the completely mixed state $\frac1{2^n}\sum_k\ket{k}\bra{k}$, and
$E_k$-queries reveal no information about $k$.

\textbf{(b)} By (a), in every branch $K=k$ the adversary's
direct $P/P^{-1}$ queries are made in a state independent of $S_k$
(the $E$-interface, folded into the adversary's internal computation, does not
bias the direct queries toward $S_k$). Lemma~\ref{lem:owth-perm} therefore
applies with marked set $S_k$, whose size is $M=2^m$ out of $N=2^{n+m}$,
giving
\begin{equation}
\Pr[\Bad\mid K=k]\ \le\ O\Bigl(\frac{q_P^2 M}{N}\Bigr)
\ =\ O\Bigl(\frac{q_P^2}{2^n}\Bigr).
\label{eq:bad-cond}
\end{equation}
Averaging over the uniform key,
\begin{equation}
\Pr[\Bad]\ =\ \frac1{2^n}\sum_{k\in\set{n}}\Pr[\Bad\mid K=k]
\ \le\ O\Bigl(\frac{q_P^2}{2^n}\Bigr).
\label{eq:bad}
\end{equation}

\textbf{(c)} We first make precise how superposition
queries are modeled. A forward query to $P$ is the unitary
\begin{equation}
O_P:\ \ket{u}\ket{v}\ \longmapsto\ \ket{u}\ket{v\xor P(u)},
\qquad
O_{P^{-1}}:\ \ket{v}\ket{u}\ \longmapsto\ \ket{v}\ket{u\xor P^{-1}(v)},
\label{eq:query}
\end{equation}
acting on the query registers together with the permutation database. The
compressed permutation oracle implements these unitaries so that, after
$q$ queries, the joint state of database and adversary admits the
\emph{record decomposition}
\begin{equation}
\ket{\psi}\ =\ \sum_{D}\ \alpha_D\ \ket{D}\otimes\ket{\psi_D},
\qquad |\mathrm{dom}(D)|\le q ,
\label{eq:record}
\end{equation}
where each $D$ is a set of input--output pairs with distinct inputs and
distinct outputs. On a branch $\ket{D}$, a forward query of input $u$ acts as
\begin{equation}
\ket{u}\ket{D}\ \longmapsto\
\begin{cases}
\ket{u}\ket{D}, & u\in\mathrm{dom}(D),\\[4pt]
\displaystyle\frac{1}{\sqrt{N-|\mathrm{dom}(D)|}}\sum_{y\notin\mathrm{img}(D)}
\ket{u}\ket{D\cup\{(u,y)\}}, & u\notin\mathrm{dom}(D),
\end{cases}
\label{eq:lazy}
\end{equation}
and an inverse query symmetrically samples its preimage uniformly among the
still-unused inputs. Thus within every branch the fresh outputs are drawn
uniformly without replacement, so the recorded pairs form exactly a classical
lazy-sampled random injection on at most $q$ points. Crucially, the adversary retains superposition access to this injection: its queries are not reduced to classical queries, so distinguishing the injection from a random function is governed by the quantum PRP-PRF switching lemma \cite{Zha12}, not by the classical birthday bound.

For the $E_k$-interface, by (a) the key register is in the completely mixed
state and uncorrelated with the adversary, so the joint state is
$\frac1{2^n}\sum_k\ket{k}\bra{k}\otimes\rho$. Each construction is
$E_k(x)=\mathrm{post}_k(P(k\concat x))$ for the post-processing
\begin{equation}
\begin{aligned}
\mathrm{post}_k(y) &= y\xor(k\concat 0^m), &(E^{I}),\\
\mathrm{post}_k(y) &= y\xor(k\concat x),\ &(E^{II}),\\
\mathrm{post}_k(y) &= \trunc_r(y), &(E^{III}).
\end{aligned}
\end{equation}
Hence an $E_k$-query is
\begin{equation}
\ket{x}\ket{w}\ \longmapsto\ \ket{x}\ket{w\xor E_k(x)}
\ =\ \ket{x}\ket{w\xor \mathrm{post}_k\bigl(P(k\concat x)\bigr)},
\label{eq:Ek-query}
\end{equation}
i.e., a single forward query to $P$ at the slice point $k\concat x$, followed by
the post-processing $\mathrm{post}_k$. A superposition $E_k$-query applies the
same linear operator to a superposition of inputs. Then, by the record
decomposition \eqref{eq:record}, it records the slice points $k\concat x_i$ and lazily samples their
images
\[
u_i=P(k\concat x_i),\ z_i=\mathrm{post}_k(u_i),\ i=1,\ldots,q_E,
\]
where the $u_i$ are distinct and drawn without replacement from $\{0,1\}^{n+m}\setminus img(D)$, i.e., a random injection.

Writing $\mathcal{I}_k$ for the uniform distribution over injective $q_E$-tuples $u=(u_1,\ldots,u_{q_E})\in(\{0,1\}^{n+m}\setminus img(D))^{q_E}$ and $\mathrm{post}_k$ for the componentwise post-processing. Then the output tuple $Z=(z_1,\ldots,z_{q_E})$ has distribution
\[
D_{E_k|\lnot\Bad}=\mathrm{post}_k(\mathcal{I}_k),
\]
so the relevant distance is the quantum total-variation distance
\[
\mathrm{TV}(D_{E_k|\lnot\Bad},D_R)=\mathrm{TV}(\mathrm{post}_k(\mathcal{I}_k),D_R),
\]
which is analyzed below via the quantum switching lemma.

Condition on $\lnot\Bad$ and fix $K=k$. Let $V\subseteq\set{n+m}$ be the set of
image values of $P$ already determined by the direct queries (each direct query
fixes one input--output pair, hence one image, so $|V|\le q_P$). Under
$\lnot\Bad$ no direct query touches any of the slice points $k\concat x_i$. By the lazy-sampling rule, the images $u_i=P(k\concat x_i)$ of the $q_E$ distinct
construction inputs $x_1,\dots,x_{q_E}$ are sampled uniformly without
replacement from the still-unused outputs $\set{n+m}\setminus V$: the tuple
$(u_1,\dots,u_{q_E})$ is uniform over all injective $q_E$-tuples of distinct
values in $\set{n+m}\setminus V$. We compare this with the ideal case
$V=\varnothing$, in which the tuple is uniform over all injective $q_E$-tuples
in $\set{n+m}$. The two distributions agree conditioned on the tuple avoiding
$V$. Thus, their total variation distance, denoted $\mathrm{TV}_{\mathrm{excl}}$,
equals the probability that a uniform injective tuple over $\set{n+m}$ meets
$V$:
\begin{equation}
\begin{aligned}
\mathrm{TV}_{\mathrm{excl}}
&\ =\ 1-\prod_{i=0}^{q_E-1}\frac{N-|V|-i}{N-i}
\ \le\ \frac{q_E\,|V|}{N-q_E}\\
&\ \le\ \frac{q_P\,q_E}{N-q_E}
\ \le\ \frac{2\,q_Pq_E}{N}
\ \le \frac{q_P^2}{2^{n+m}}+\frac{q_E^2}{2^{n+m}},
\end{aligned}
\label{eq:tv-excl}
\end{equation}
using $|V|\le q_P$ and $q_E\le N/2$.
Thus, we have
\begin{equation}
\begin{aligned}
\mathrm{TV}(D_{E_k|\lnot\Bad},D_R)&\le \mathrm{TV}_{\mathrm{excl}}+\mathrm{TV}(D_{E_k},D_R)\\
&\le \frac{q_P^2}{2^{n+m}}+\frac{q_E^2}{2^{n+m}}+ \mathrm{TV}(D_{E_k},D_R).
\end{aligned}
\label{eq:absorb}
\end{equation}
For the second term $\mathrm{TV}(D_{E_k},D_R)$, it suffices to
compare a uniformly random injection of $q_E$ values into $\mathrm{Img}(R)$ with
$q_E$ independent uniform values in $\mathrm{Img}(R)$.

\emph{Random injection versus random function (quantum).} Classically, a uniformly random injection of $q_E$ values into $\mathrm{Img}(R)$ is at total-variation distance $\mathrm{TV}_{\mathrm{inj}}=O(q_E^2/|\mathrm{Img}(R)|)$ from $q_E$ independent uniform values in $\mathrm{Img}(R)$ (the birthday bound). For a quantum adversary issuing $q_E$ superposition queries the bound is larger: by the quantum PRP-PRF switching lemma \cite{Zha12}, a random injection and a random function are at quantum total-variation distance
\begin{equation}
\mathrm{TV}_{\mathrm{inj}}=O\Bigl(\frac{q_E^3}{|\mathrm{Img}(R)|}\Bigr),
\label{eq:tv-inj}
\end{equation}
the extra factor of $q$ arising from the coherent accumulation of collision amplitudes across superposition queries. We now apply \eqref{eq:tv-inj} to each post-processing.

\emph{Construction $E_k^I$.} The fixed mask $y\mapsto y\oplus (k\parallel 0^m)$ is a bijection of $\{0,1\}^{n+m}$, so the outputs $z_i=u_i\oplus (k\parallel 0^m)$ again form a uniformly random injection of $q_E$ values into $\set{n+m}$; by \eqref{eq:tv-inj} they are within $O(\frac{q_E^3}{2^{n+m}})$ of the outputs of the random function $R$.

\emph{Construction $E_k^{II}$.} Here $E_k^{II}(x)=P(k\parallel x)\oplus (k\parallel x)=E_k^{I}(x)\oplus (0^n\parallel x)$, where $0^n\parallel x$ is a public value depending only on the adversary's own query input $x$. The two constructions are therefore equivalent under a public post-processing, so $E_k^{II}$ enjoys the same $O(\frac{q_E^3}{2^{n+m}})$ distance.

\emph{Construction $E_k^{III}$.} Let $R_{full}:\{0,1\}^m\rightarrow\{0,1\}^{n+m}$ be a random function; then $\mathrm{trun}_r(R_{full})$ is identically distributed to the ideal $R:\{0,1\}^m\rightarrow\{0,1\}^r$. Since truncation is a deterministic post-processing, the data-processing inequality for total-variation distance gives
\begin{equation}
\mathrm{TV}(D_{E_k},D_R)=\mathrm{TV}(E_k,R)\leq\mathrm{TV}(P(k\parallel\cdot),R_{full})=O\Bigl(\frac{q_E^3}{2^{n+m}}\Bigr),
\label{eq:tv-trunc}
\end{equation}
by \eqref{eq:tv-inj}, since $P(k\parallel\cdot)$ is a random injection into $\{0,1\}^{n+m}$.


By \eqref{eq:absorb}, $\mathrm{TV}(D_{E_k|\lnot\Bad},D_R)\leq \frac{q_P^2}{2^{n+m}}+ \mathrm{TV}(D_{E_k},D_R)$, since $\frac{q_E^2}{2^{n+m}}$ would be absorbed into $\mathrm{TV}(D_{E_k},D_R)$ for all the constructions
$E^{I}_k$, $E^{II}_k$, $E^{III}_k$. This completes the proof. \qed
\end{proof}

\section{Quantum Pseudorandomness of $E^I_k(x)$}\label{sec:constr1}

\subsection{Construction and Security Model}

Construction~1 was defined in Definition~\ref{def:V1}. For every key $k$, the
map $x\mapsto E^I_k(x)$ is an injection from $\set{m}$ into $\set{n+m}$: if
$E^I_k(x)=E^I_k(x')$ then $P(k\concat x)=P(k\concat x')$, so $x=x'$ by the
injectivity of $P$. Thus $E^I_k$ is a permutation onto its image---a QPRP in
the sense of a length-expanding pseudorandom injection. When $n\ge 1$ the
codomain strictly exceeds the domain.

We prove security in the Q2 model under \emph{forward-only} access to the
construction: the adversary may query $E^I_k$ in superposition, but is not
given $E^{I,-1}_k$. This models the practically most common usage of a
permutation-based primitive (encryption-like forward evaluation). Since the
adversary cannot query the inverse, the ideal target is a random function
$R:\set{m}\to\set{n+m}$; the injectivity of the real construction is not
exploitable forward-only except through the gap between a random injection and a random function, which by the quantum PRP-PRF switching lemma is $O(q_E^3/2^{n+m})$, exactly the second term of our bound.

\subsection{QPRP Security Proof}

\begin{theorem}\label{thm:V1-Q2}
For Construction~1 in the Q2 model with forward-only access to $E^I_k$, any
quantum adversary making $q_P$ quantum queries to $P/P^{-1}$ and $q_E$ quantum queries to
$E^I_k$ has advantage
\begin{equation}\label{eq:c1-adv}
\Adv^{\mathrm{QPRP}}_{\calA}\le O\!\left(\frac{q_P^2}{2^n}+\frac{q_E^3}{2^{n+m}}\right).
\end{equation}
\end{theorem}

\begin{proof}
Consider the two worlds
\begin{equation}\label{eq:c1-worlds}
W_0=(P,\,E^I_k),\qquad W_1=(P,\,R),
\end{equation}
where in both worlds $P\sample\Perm(n+m)$ and $k\sample\set{n}$, while in $W_1$
the construction oracle is an independent uniform random function
$R:\set{m}\to\set{n+m}$. The adversary has forward access to the second oracle
only. By the definition of the advantage (Section~\ref{sec:models}),
\begin{equation}\label{eq:c1-advdef}
\Adv^{\mathrm{QPRP}}_{\calA}
\ =\ \Bigl|\Pr[\calA^{P,P^{-1},E^I_k}=1]-\Pr[\calA^{P,P^{-1},R}=1]\Bigr| .
\end{equation}

\emph{Bad event.} Let $\Bad$ be the event that a direct $P$ or $P^{-1}$ query
touches the marked slice $S_k=\{k\concat x:x\in\set{m}\}$. Applying
Lemma~\ref{lem:decouple}(b) with $M=2^m$ and $N=2^{n+m}$ gives
\begin{equation}\label{eq:c1-bad}
\Pr[\Bad]\ \le\ O\Bigl(\frac{q_P^2\,2^m}{2^{n+m}}\Bigr)
\ =\ O\Bigl(\frac{q_P^2}{2^n}\Bigr).
\end{equation}
We now decompose the advantage along the bad event. Couple the two worlds by
using the \emph{same} permutation $P$ and the \emph{same} answers to the direct
$P/P^{-1}$ queries in $W_0$ and $W_1$; this is legitimate because in both
worlds $P\sample\Perm(n+m)$ is independent of the second oracle. Under this
coupling, $\Bad$---determined solely by the direct queries hitting $S_k$---is
the \emph{same} event in both worlds, with common probability $p=\Pr[\Bad]$.
Write $D_{W_0}$ for the distribution of the adversary's transcript in $W_0$ and
split it into the good and bad branches,
$D_{W_0}=(1-p)\,D_{W_0\mid\lnot\Bad}+p\,D_{W_0\mid\Bad}$. Since a distinguisher
separates two distributions by at most their total-variation distance,
$\Adv^{\mathrm{QPRP}}_{\calA}\le\mathrm{TV}(D_{W_0},D_{W_1})$. By convexity of
$\mathrm{TV}$ in its first argument, the right-hand side is at most
$(1-p)\,\mathrm{TV}(D_{W_0\mid\lnot\Bad},D_{W_1})+p$, because
$\mathrm{TV}(D_{W_0\mid\Bad},D_{W_1})\le1$; as $1-p\le1$, this is in turn at
most $\mathrm{TV}(D_{W_0\mid\lnot\Bad},D_{W_1})+p$. Hence
\begin{equation}\label{eq:c1-couple}
\Adv^{\mathrm{QPRP}}_{\calA}
\ \le\ \Pr[\Bad]
\ +\ \mathrm{TV}\Bigl(D_{W_0\mid\lnot\Bad},\ D_{W_1}\Bigr),
\end{equation}
where $D_{W_0\mid\lnot\Bad}$ is the distribution of the adversary's view in
$W_0$ conditioned on $\lnot\Bad$ and $D_{W_1}$ the view in $W_1$. The term
$\Pr[\Bad]$ is bounded by \eqref{eq:c1-bad}; the $\mathrm{TV}$ term, bounded
next, measures how far the good branch of the real world is from the ideal
world.

\emph{The $\lnot\Bad$ branch.} As in Lemma~\ref{lem:decouple}(c), superposition
queries are reduced by the compressed permutation oracle to a lazily sampled
random injection on the recorded points. Conditioned on $\lnot\Bad$,
every direct query has recorded an input outside $S_k$, so by lazy sampling the
values of $P$ on $S_k$ are independent of all direct-query answers; the only
information the adversary ever obtains about $P|_{S_k}$ is carried by the
$E^I_k$-outputs. Now $E^I_k$ is
injective (Section~\ref{sec:constr1}), so its outputs on the $q_E$ distinct
queried inputs $x_1,\dots,x_{q_E}$ are
\begin{equation}\label{eq:c1-zi}
z_i\ =\ P(k\concat x_i)\xor(k\concat 0^m),\qquad i=1,\dots,q_E,
\end{equation}
where $u_i=P(k\concat x_i)$ are $q_E$ distinct values forming a uniformly random
injection of $q_E$ points into $\set{n+m}$ (Lemma~\ref{lem:decouple}(c)). The
fixed mask $y\mapsto y\xor(k\concat 0^m)$ is a bijection of $\set{n+m}$, so
$z_1,\dots,z_{q_E}$ are again a uniformly random injection.
By Lemma~\ref{lem:decouple}(c), this injection is within quantum total-variation distance $O(q_E^3/2^{n+m})$ of the outputs of the random function $R$ (the quantum PRP-PRF switching lemma); hence
\begin{equation}\label{eq:c1-tv-final}
\mathrm{TV}\Bigl(D_{W_0\mid\lnot\Bad},\ D_{W_1}\Bigr)
\leq\ O\Bigl(\frac{q_E^3}{2^{n+m}}+\frac{q_P^2}{2^{n+m}}\Bigr).
\end{equation}

Combining with \eqref{eq:c1-couple} and Lemma~\ref{lem:decouple}(b),
\begin{equation}\label{eq:c1-adv-final}
\Adv^{\mathrm{QPRP}}_{\calA}
\ \le\ O\Bigl(\frac{q_P^2}{2^n}\Bigr)+O\Bigl(\frac{q_E^3}{2^{n+m}}\Bigr),
\end{equation}
as claimed. \qed
\end{proof}

\subsection{Matching Quantum Attack}
Theorem \ref{thm:V1-Q2} has proved $E^I_k$ is quantum secure PRFs in QIPM. We propose a matching quantum attack, and this attack uses only classical query to $E^I_k$.
\begin{theorem}[Tightness]\label{thm:V1-tight}
There exists a quantum adversary making $O(2^{n/2})$ quantum queries to $P^{-1}$ and one
classical (forward) query to $E^I_k$.
\end{theorem}

\begin{proof}
The attack runs as follows.
\begin{enumerate}[label=\arabic*.]
\item Query $E^I_k$ once (classically, forward) on a fixed input $x$ and record
\begin{equation}\label{eq:c1atk-y}
y\ =\ E^I_k(x)\ =\ P(k\concat x)\xor(k\concat 0^m).
\end{equation}
\item For a candidate key $k'$ define the predicate
\begin{equation}\label{eq:c1atk-V}
V(k')\ =\ \bigl[P^{-1}\bigl(y\xor(k'\concat 0^m)\bigr)\bigr]_{[1..n]}\xor k',
\end{equation}
where $[\cdot]_{[1..n]}$ keeps the first $n$ bits; a key $k'$ is \emph{marked}
iff $V(k')=0^n$. Each evaluation of $V$ costs one $P^{-1}$ query.
\item Run Grover's search over $\set{n}$ with oracle $O$ ($O(k')=1\ \mathrm{iff}\ V(k')=0^n$)
for $t$ iterations, measure the key register to obtain $k'$, verify
$V(k')=0^n$ with one further $P^{-1}$ query, and output $1$ iff the check passes.
\end{enumerate}

For the true key,
$y\xor(k\concat 0^m)=P(k\concat x)$, hence
$P^{-1}(y\xor(k\concat 0^m))=k\concat x$ and
\begin{equation}\label{eq:c1atk-Vk}
V(k)\ =\ (k\concat x)_{[1..n]}\xor k\ =\ k\xor k\ =\ 0^n,
\end{equation}
so $k$ is always marked. For a false key $k'\neq k$,
\begin{equation}\label{eq:c1atk-yk}
y\xor(k'\concat 0^m)
\ =\ P(k\concat x)\xor\bigl((k\xor k')\concat 0^m\bigr)
\end{equation}
is a value different from $P(k\concat x)$ (because $k\xor k'\neq0$), so its
preimage under $P$ is uniform over $\set{n+m}\setminus\{k\concat x\}$. Among
these $2^{n+m}-1$ points exactly $2^m$ have prefix $k'$, whence
\begin{equation}\label{eq:c1atk-pr}
\Pr[V(k')=0^n]
\ =\ \frac{2^m}{2^{n+m}-1}\ \approx\ 2^{-n}.
\end{equation}
According to Grover's algorithm, the adversary would search the true key from the space $\{0,1\}^n$, and should iterate $t=\sqrt{2^n}$ times before quantum measurement.\qed
\end{proof}

\section{Quantum Pseudorandomness of $E^{II}_k(x)$}\label{sec:constr2}

\subsection{Construction}

Construction~2 was defined in Definition~\ref{def:V2}. It maps $\set{m}$ into
$\set{n+m}$ and is not a permutation of a single set when $n\ge1$; its
security target is a random function $R:\set{m}\to\set{n+m}$ independent of
$P$. This is precisely the feed-forward structure of ChaCha20, in which the
initial state (key, nonce, counter, constants) is permuted and XORed back with
itself.

\subsection{QPRF Security Proof}

\begin{theorem}[QPRF security in the Q2 model]\label{thm:V2-Q2}
For Construction~2 in the Q2 model, any quantum adversary making $q_P$ quantum queries
to $P/P^{-1}$ and $q_E$ quantum queries to $E^{II}_k$ has advantage
\begin{equation}\label{eq:c2-adv}
\Adv^{\mathrm{QPRF}}_{\calA}\le O\!\left(\frac{q_P^2}{2^n}+\frac{q_E^3}{2^{n+m}}\right).
\end{equation}
\end{theorem}

\begin{proof}
The argument parallels Theorem~\ref{thm:V1-Q2}, but the mask now depends on the
input, so the output-distribution step needs its own derivation. Consider the
two worlds $W_0=(P,E^{II}_k)$ and $W_1=(P,R)$ with $P\sample\Perm(n+m)$,
$k\sample\set{n}$ and $R:\set{m}\to\set{n+m}$ uniform and independent, and let
$\Bad$ be the event that a direct $P/P^{-1}$ query touches
$S_k=\{k\concat x:x\in\set{m}\}$. Lemma~\ref{lem:decouple}(b) gives
$\Pr[\Bad]\le O(q_P^2/2^n)$, and coupling the two worlds on $P$ and the direct
answers yields
\begin{equation}\label{eq:c2-couple}
\Adv^{\mathrm{QPRF}}_{\calA}
\ \le\ \Pr[\Bad]+\mathrm{TV}\Bigl(D_{W_0\mid\lnot\Bad},D_{W_1}\Bigr) .
\end{equation}

It remains to bound the total-variation term. As in
Lemma~\ref{lem:decouple}(c), superposition queries are reduced by the
compressed permutation oracle to a lazily sampled random injection on the
recorded points. Condition on $\lnot\Bad$ and fix $K=k$; write
$N=2^{n+m}$. By lazy sampling the values $u_i=P(k\concat x_i)$ on the $q_E$
distinct queried inputs $x_1,\dots,x_{q_E}$ form a uniformly random injection
of $q_E$ points into $\set{n+m}$, and
\begin{equation}\label{eq:c2-zi}
z_i\ =\ u_i\xor(k\concat x_i),\qquad i=1,\dots,q_E.
\end{equation}
Since $u_i\oplus(k\concat x_i)=u_i\oplus(k\concat 0^m)\oplus(0^n\concat x_i)$, we have
\begin{equation}
z_i\ =\ E_k^I(x_i)\xor(0^n\concat x_i),
\end{equation}
where $0^n\concat x_i$ is a public value depending only on the adversary's own query input $x_i$.
The construction $E_k^{II}$ is therefore equivalent to $E_k^I$ under a public post-processing, so by Lemma~\ref{lem:decouple}(c) its outputs are within quantum total-variation distance
\begin{equation}\label{eq:c2-tv-final}
\mathrm{TV}\Bigl(D_{W_0\mid\lnot\Bad},D_{W_1}\Bigr)
\ =\ O\Bigl(\frac{q_E^3}{2^{n+m}}+\frac{q_P^2}{2^{n+m}}\Bigr),
\end{equation}
and hence
\begin{equation}\label{eq:c2-adv-final}
\Adv^{\mathrm{QPRF}}_{\calA}
\ \le\ O\Bigl(\frac{q_P^2}{2^n}\Bigr)+O\Bigl(\frac{q_E^3}{2^{n+m}}\Bigr) .
\end{equation}
\qed
\end{proof}

\subsection{Matching Quantum Attack}
The matching quantum attack against $E^{II}_k(x)$ is almost the same as the Grover-based attack of Theorem~\ref{thm:V1-tight}. The only difference is that the mask $k\concat 0$ should be replaced with $k\concat x$: after obtaining
$y=E^{II}_k(x)=P(k\concat x)\xor(k\concat x)$, one checks candidate keys via
$V(k')=\bigl[P^{-1}(y\xor(k'\concat x))\bigr]_{[1..n]}\xor k'$, which equals
$0^n$ exactly at the true key. Hence Construction~2 also admits an attack with
complexity $O(2^{n/2})$, matching the dominant term of the upper bound.

\section{Minimal QPRF from a Public Permutation}\label{sec:minimality-prf}

We now turn to the PRF analogue. Construction~2 is a QPRF, but is it minimal?
The natural candidate one would try first is the \emph{un-masked} construction
\begin{equation}\label{eq:c3-unmasked}
E_k(x)=P(k\concat x),
\end{equation}
which uses a single permutation call, a single key, and no mask. It is,
however, trivially insecure: one classical query to $E_k$ returns
$y=P(k\concat x)$, and one classical query to $P^{-1}$ returns
$P^{-1}(y)=k\concat x$, revealing the key. The issue is that the full
$(n+m)$-bit permutation output fully determines its preimage.

A one-bit change repairs this: \emph{truncate} the output. Construction~3
(Definition~\ref{def:V3}),
\begin{equation}\label{eq:c3-def}
E^{III}_k(x)=\trunc_r\bigl(P(k\concat x)\bigr),\qquad 1\le r<n+m ,
\end{equation}
keeps only $r<n+m$ bits of the permutation output, so the adversary no longer
learns a full permutation output and cannot invert. We prove that this
truncated construction is already a QPRF in the quantum ideal permutation
model.

\begin{remark}[Keyak's first round]
Construction~3 is exactly the one-permutation-call core of \emph{Keyak}~\cite{BDPVK16}, which is the first round of
the CAESAR candidate. Keyak's Motorist mode
initializes its $b$-bit state to zero and absorbs the secret key into the
leading bits of the state, so that the key is a prefix of the permutation
input; the nonce and message occupy the remaining rate bits, with the capacity
fixed to zero. It then applies the Keccak-$p$ permutation once and squeezes the
$r$-bit rate, i.e., computes $\trunc_r(P(k\concat x))$ with $P$ the Keccak-$p$
permutation. Theorem~\ref{thm:V3} therefore applies to this step.
\end{remark}

\begin{theorem}[QPRF security of the truncated construction]\label{thm:V3}
For Construction~3 with $1\le r<n+m$, any quantum adversary making $q_P$ quantum
queries to $P/P^{-1}$ and $q_E$ quantum queries to $E^{III}_k$ has advantage
\begin{equation}\label{eq:c3-adv}
\Adv^{\mathrm{QPRF}}_{\calA}\le O\!\left(\frac{q_P^2}{2^n}+\frac{q_P^2}{2^{n+m-r}}+\frac{q_E^3}{2^{n+m}}\right).
\end{equation}
The two Grover terms combine into $q_P^2/2^{\min(n,n+m-r)}$: the $2^n$ term is
the forward search over the $n$-bit key, and the $2^{n+m-r}$ term is the search
over the $n+m-r$ hidden output bits through $P^{-1}$, which is why the security
degrades as $r$ approaches $n+m$.
\end{theorem}

\begin{proof}
Compared with Theorem~\ref{thm:V1-Q2}, truncation introduces a second,
$r$-dependent bad event, which is the source of the new term.

\emph{First bad event.} Let $\Bad_1$ be the event that a direct $P$ or $P^{-1}$
query touches the slice $S_k=\{k\concat x:x\in\set{m}\}$;
Lemma~\ref{lem:decouple}(b) gives
\begin{equation}\label{eq:c3-bad1}
\Pr[\Bad_1]\ \le\ O\Bigl(\frac{q_P^2}{2^n}\Bigr).
\end{equation}

\emph{Second bad event.} Conditioned on $\lnot\Bad_1$, an output
$z=\trunc_r(P(k\concat x))$ reveals only that the full value
$v^*=P(k\concat x)$ lies in the \emph{fiber}
\begin{equation}\label{eq:c3-fiber}
F_z\ =\ \bigl\{z\concat u : u\in\set{n+m-r}\bigr\},
\qquad |F_z|=2^{n+m-r}=:L ,
\end{equation}
uniformly over $F_z$, and recovering $v^*$ (one $P^{-1}$ query to $v^*$, whose
preimage $k\concat x$ ends in $x$) reveals $k$. This is an unstructured search
for a single hidden element among $L$ candidates, so by the optimality of
Grover's search~\cite{Gro96,BBHT98} the adversary recovers $k$ with probability
\begin{equation}\label{eq:c3-bad2}
\Pr[\Bad_2]\ \le\ O\Bigl(\frac{q_P^2}{L}\Bigr)
\ =\ O\Bigl(\frac{q_P^2}{2^{n+m-r}}\Bigr),
\end{equation}
where $\Bad_2$ denotes this key-recovery event.

It remains to bound the output distribution under $\lnot\Bad_1\land\lnot\Bad_2$.
As in Lemma~\ref{lem:decouple}(c), superposition queries are reduced by the
compressed permutation oracle to a lazily sampled random injection on the
recorded points. Condition on $\lnot\Bad_1$ and fix $K=k$, and
write $N=2^{n+m}$. By lazy sampling the values $u_i=P(k\concat x_i)$ on the
$q_E$ distinct queried inputs form a uniformly random injection of $q_E$ points
into $\set{n+m}$, and the construction outputs
\begin{equation}\label{eq:c3-zi}
z_i\ =\ \trunc_r(u_i)\ \in\ \set{r}.
\end{equation}
By Lemma~\ref{lem:decouple}(c), truncation is a deterministic post-processing of the random injection $P(k\concat\cdot)$. Letting $R:\{0,1\}^m\rightarrow\{0,1\}^r$ be the ideal random function, the data-processing inequality for total-variation distance and the quantum PRP-PRF switching lemma give
\begin{equation}\label{eq:c3-tv}
\begin{aligned}
\mathrm{TV}(D_{E_k|\lnot\Bad},D_R)&\leq\mathrm{TV}(\mathrm{trunc}_r(P(k\concat\cdot)),R)+O(q_P^2/2^{n+m})\\
&\leq O(q_P^2/2^{n+m})+O\Bigl(\frac{q_E^3}{2^{n+m}}\Bigr).
\end{aligned}
\end{equation}
Consequently
\begin{equation}\label{eq:c3-adv-final}
\Adv^{\mathrm{QPRF}}_{\calA}
\ \le\ \Pr[\Bad_1]+\Pr[\Bad_2]+O\Bigl(\frac{q_E^3}{2^{n+m}}\Bigr)
\ \le\ O\Bigl(\frac{q_P^2}{2^n}+\frac{q_P^2}{2^{n+m-r}}+\frac{q_E^3}{2^{n+m}}\Bigr),
\end{equation}
which proves the theorem. The two Grover terms are governed by the smaller
space: for $r\le m$ the $n$-bit key is the bottleneck and the bound is
$O(q_P^2/2^n+q_E^3/2^{n+m})$, whereas for $r>m$ the hidden suffix is the
bottleneck and the bound is $O(q_P^2/2^{n+m-r}+q_E^3/2^{n+m})$. \qed
\end{proof}

\begin{remark}[Why $r$ appears in the bound, and why $r<n+m$ is essential]
If $r=n+m$ (no truncation), then $E_k(x)=P(k\concat x)$ fully: one classical
$E_k$-query reveals the full permutation output $P(k\concat x)$, which the
adversary inverts via $P^{-1}$ to obtain $k\concat x$. This is exactly the limit
of the fiber term as $r\to n+m$: the fiber size $2^{n+m-r}$ shrinks to $1$, so
$q_P^2/2^{n+m-r}$ becomes $\Theta(1)$ and the bound degenerates. More
generally, truncation hides only $n+m-r$ bits of the permutation output, and
those hidden bits are Grover-searchable through $P^{-1}$; this is the
$q_P^2/2^{n+m-r}$ term, so the output length $r$ \emph{does} appear in the
bound. Only in the small-truncation regime $r\le m$ (where $n+m-r\ge n$, so the
$n$-bit key is the bottleneck) does the bound reduce to
$O(q_P^2/2^n+q_E^3/2^{n+m})$ and match Constructions~1 and~2. This is the
sponge picture, in which the hidden suffix $n+m-r$ is the \emph{capacity} and
the term $q_P^2/2^{n+m-r}$ is the capacity term of the standard sponge bound.
\end{remark}

Both Grover terms are tight. The forward key search of
Theorem~\ref{thm:V1-tight} applies with the predicate
$V(k')=\bigl[\trunc_r(P(k'\concat x))=\trunc_r(P(k\concat x))\bigr]$
(evaluated via $P$), matching the $q_P^2/2^n$ term, and the fiber search of the
proof above (Grover over the $2^{n+m-r}$ hidden suffix bits through $P^{-1}$)
matches the $q_P^2/2^{n+m-r}$ term. Construction~3 therefore has advantage
$\Theta(q_P^2/2^{\min(n,n+m-r)}+q_E^3/2^{n+m})$. It matches Constructions~1
and~2 exactly in the regime $r\le m$, where it is structurally the simplest
possible QPRF: one permutation call, one key, and a truncation.

\paragraph{Minimality and relation to the keyed sponge.}
Construction~3 is one of the \emph{prefix keyed sponges} in its single-block,
single-permutation form: the key $k$ is concatenated before the message $x$
inside the permutation input, and the output is truncated. The concrete
instantiation KMAC~\cite{NIST-SP800-185} realizes this structure, and its bound
$q_P^2/2^{\min(n,n+m-r)}$ is exactly the familiar sponge bound in which the
hidden suffix $n+m-r$ plays the role of the capacity. Concatenating the key at
the prefix yields a provably quantum-secure PRF, in contrast to keying schemes
that XOR the key into the message position (the single-key Even--Mansour
cipher), which Simon's algorithm breaks. We therefore conclude: (i)
Even--Mansour is the minimal classical PRP but is not quantum-secure, and
$E^I_k$ is the minimal QPRP in the single-call regime; (ii) the un-masked
$P(k\concat x)$ is the natural single-call candidate for a PRF but is trivially
insecure, and its truncation $\trunc_r(P(k\concat x))$ is the minimal QPRF obtainable from a single public permutation call,
achieving the optimal $\Theta(q_P^2/2^n+q_E^3/2^{n+m})$ bound in the regime
$r\le m$.

\section{Comparison and Analysis}\label{sec:minimality}
In this article, we can conclude that \emph{concatenation}-based keying is a more \emph{efficient} way to achieve quantum security. XOR-based keying is fragile quantumly: the Even-Mansour cipher is
broken by Simon's algorithm in the Q2 model, while our concatenation-keyed constructions are provably secure in
the Q2 model.

We explain why output masking (and truncation) matter.
If the output were not masked at all---i.e., $E_k(x)=P(k\concat x)$---one
classical query to $E_k$ followed by one classical query to $P^{-1}$ recovers
$k\concat x$ and hence the key. The masks $k\concat 0^m$ and $k\concat x$, or
equivalently truncating the output to fewer than $n+m$ bits, prevent the
adversary from ``aligning'' $E_k$ outputs with $P$ outputs, which is the crux
of the security proofs.

In the constructions $E^{I}_k$ and $E^{II}_k$, the mask must contain the key. The reason is as follows.
The security of $E^{I}_k$ and $E^{II}_k$ rests on the fact that their masks
$k\concat 0^m$ and $k\concat x$ carry the secret key $k$ in the first $n$ bits,
so the adversary cannot strip the mask off the output. If the mask were instead
public---say $E_k(x)=P(k\concat x)\xor(0^n\concat x)$, whose mask $0^n\concat x$
is fully known---then the adversary computes
$E_k(x)\xor(0^n\concat x)=P(k\concat x)$ and, with one further query to
$P^{-1}$, recovers $k\concat x$; a single forward query and a single inverse
query thus break the construction outright, exactly as for the unmasked
$P(k\concat x)$. The general criterion is that the $n$ mask bits aligned with
the key must be $k$-dependent (secret), whereas the $m$ bits aligned with the
message may be public.

Alagic, Carolan, Majenz and Tokat~\cite{ACMT26} proved that any deterministic
construction $Q^P_k:[D]\to[D]$ that uses a \emph{single} forward query to a
public permutation $P:[N]\to[N]$ is quantumly insecure. Consequently, to obtain a quantum-secure PRP one must
either use at least two permutation calls (as in two-round EM~\cite{ACMT26})
or enlarge the codomain relative to the domain. Construction~1 does the latter: $E^I_k:\set{m}\to\set{n+m}$
is a \emph{length-expanding} injection, not a permutation of a single set, so
it escapes the impossibility result while using only one permutation call and
one $n$-bit key. In this sense $E^I_k$ is a minimal QPRP in the single-call
regime: Even--Mansour is the minimal classical PRP from a public permutation
but is not quantum-secure, whereas $E^I_k$ is the minimal quantum-secure
permutation-like primitive obtainable from a single call.

\begin{credits}
\subsubsection{\ackname}
This work is supported by the National Cyber Security-National Science and
Technology Major Project (No.\ 2026ZD1500800).

\subsubsection{\discintname}
The authors have no competing interests to declare that are relevant to the
content of this article.

\subsubsection{AI Usage Statement.}
The proof of Lemma \ref{lem:owth-perm} was completed with the assistance of Deepseek LLM. For the remaining proofs, we attempted to use Deepseek, however it did not yield success. The primary contributions were completed manually. The English expression throughout the manuscript was optimized using Deepseek.
\end{credits}


\end{document}